\documentclass[aip,jcp,reprint,amsmath,amssymb,floatfix]{revtex4-2}
\usepackage{graphicx}
\usepackage{dcolumn}
\usepackage{bm}
\usepackage[version=3]{mhchem}
\usepackage{subcaption}% (a)/(b) panels used in several figures
\usepackage{xr}
\usepackage{epstopdf}
\usepackage[colorlinks=true,citecolor=blue,linkcolor=blue,urlcolor=blue]{hyperref}

\begin{document}

\preprint{AIP/JCP}

\title{Electric-Field Modulated Ion Adsorption Governs Protein Crystallisation and Phase Separation}

\author{Agaya Johnson}
\email{agaya.johnson@univie.ac.at}
\affiliation{Faculty of Physics, University of Vienna, Boltzmanngasse 5, 1090 Vienna, Austria}

\author{Debes Ray}
\affiliation{Institute of Biological Information Processing IBI-4, Forschungszentrum J\"ulich, 52425 J\"ulich, Germany}
\affiliation{Solid State Physics Division, Bhabha Atomic Research Centre, Trombay, Mumbai 400085, India}
\affiliation{Homi Bhabha National Institute, Anushaktinagar, Mumbai 400094, India}

\author{Lisa Keminer}
\affiliation{Faculty of Mathematics and Natural Sciences, Heinrich Heine University D\"usseldorf, 40225 D\"usseldorf, Germany}

\author{Mahnoush Madani}
\affiliation{Faculty of Mathematics and Natural Sciences, Heinrich Heine University D\"usseldorf, 40225 D\"usseldorf, Germany}

\author{Jan K. G. Dhont}
\affiliation{Institute of Biological Information Processing IBI-4, Forschungszentrum J\"ulich, 52425 J\"ulich, Germany}
\affiliation{Faculty of Mathematics and Natural Sciences, Heinrich Heine University D\"usseldorf, 40225 D\"usseldorf, Germany}

\author{Florian Platten}
\email{florian.platten@hhu.de}
\affiliation{Institute of Biological Information Processing IBI-4, Forschungszentrum J\"ulich, 52425 J\"ulich, Germany}
\affiliation{Faculty of Mathematics and Natural Sciences, Heinrich Heine University D\"usseldorf, 40225 D\"usseldorf, Germany}

\author{Sofia S. Kantorovich}
\email{sofia.kantorovich@univie.ac.at}
\affiliation{Faculty of Physics, University of Vienna, Boltzmanngasse 5, 1090 Vienna, Austria}

\date{\today}

\begin{abstract}
Alternating electric fields favour crystallisation and suppress liquid--liquid phase separation (LLPS) in protein--salt solutions, as recently shown for lysozyme in the presence of sodium thiocyanate (NaSCN); yet, the molecular origin of these observations remains unresolved. We introduce a coarse-grained, patchy-ellipsoid protein model in which explicit ions interact with a heterogeneously charged protein surface through tunable short-range sticky potentials and long-range Coulomb forces. Implicit-solvent Langevin dynamics simulations of a single protein were performed across a systematic grid of patch--ion potential forms, stickiness parameters, and applied field amplitudes. With increasing field, the number of adsorbed SCN$^{-}$ ions decreases for long-ranged patch--ion potentials but passes through a maximum for short-ranged ones; the effective protein charge, nevertheless, rises monotonically towards its bare value. The dipole moment, by contrast, passes through a maximum, which is due to the anisotropy of the adsorption with respect to the field direction. These findings offer an explanation for dedicated experiments reported here, in which the crystallisation boundary first shifts to lower salt concentration at low field and then moves upward as the field is increased, as expected for crystallisation governed by dipolar interactions. The simulations thus provide a consistent microscopic rationalisation of the field-induced effects on protein phase behaviour.
\end{abstract}

\maketitle

\section{Introduction}

Globular proteins in solution can populate a remarkably wide range of organisational states, from dispersed monomers, through disordered condensates such as clusters, gels, and amorphous aggregates, to macroscopically ordered structures such as crystals and fibrils.\cite{tenWolde1997,Stradner2020,McManus2016,Vekilov2010,Michaels2023,ValadezPerez2026} 
Which of these states is realised, and how quickly it is reached, is governed by a delicate balance between excluded-volume repulsion, screened electrostatic repulsion, and short-range attractive interactions between proteins and many others -- a balance that is highly sensitive to solution conditions such as protein concentration, salt type and concentration, pH, temperature, and specific additives.\cite{Dumetz2008,Zhang2014,Hansen2016,Lund2008,Okur2017,Hamacher2026} 
Disruptions of this balance are implicated in a range of pathologies, from cataract formation to neurodegenerative disease, and controlled protein condensation is central to pharmaceutical formulation, food engineering, and the design of protein-based materials; understanding and ultimately controlling the protein–protein interaction potential is therefore a long-standing goal in soft-matter and biophysical chemistry.\cite{Mezzenga2013,Roberts2014,Knowles2016,Chiti2017,Shen2021}

Externally applied electric fields provide another experimental handle on interactions and condensation pathways.\cite{Nanev2017,Pareja-Rivera2017,Kang2022,Cifra2026} 
Electric fields have long been used empirically to improve the size, number, and diffraction quality of protein crystals, employing direct current, alternating current, or pulsed fields, typically at field strengths in the kV~mm$^{-1}$ range and frequencies up to the MHz regime.\cite{Taleb1999,Hou2008} The mechanisms proposed to explain these effects include locally enhanced protein and ion concentrations near an electrode, dielectric polarisation, field-induced alignment of proteins and their assemblies, modification of the chemical potentials of the coexisting liquid and solid phases, and preferred crystal or protein orientations relative to the field.\cite{Hammadi2007,Koizumi2010} 
In much of this earlier work, however, relatively strong or spatially non-uniform fields were employed, and only a little is known about the full protein phase diagram in electric fields.

Recently, Ray et al.,\cite{Ray2024} studied lysozyme dissolved in acetate buffer (pH~4.5) with sodium thiocyanate (NaSCN) and mapped the protein-salt phase diagram with and without a weak, well-defined low frequency AC electric field ($\approx 3$V/mm, $1$ kHz). 
Without the field, increasing NaSCN concentration drove the solution from a homogeneous phase, through crystal-solution coexistence, into metastable liquid-liquid phase separation (LLPS) at higher salt concentrations. Applying the field shifted both boundaries, but in opposite directions: the crystallisation boundary moved to \textit{lower} salt concentration, widening the crystal-forming region, while the LLPS boundary moved to \textit{higher} salt concentration, suppressing LLPS. Crystallisation-kinetics experiments further showed reduced nucleation induction times and increased growth rates under the field, consistent with an increased driving force for crystallisation.

LLPS is controlled by the magnitude of orientationally averaged protein-protein attraction,\cite{Platten2015} whereas crystal attachment is governed by the attraction in specific, favourable orientations.\cite{Fusco2016} The shifts of the phase boundaries in opposite directions were, therefore, interpreted as evidence that the field increases the \textit{anisotropic} part of the attraction while decreasing the \textit{orientationally averaged} part.\cite{Ray2024} Mechanistically, this was attributed to field-enhanced adsorption of SCN$^{-}$ ions onto the protein.\cite{ray2025electric}

These experiments establish that a weak AC field reshapes protein-protein interactions, but the underlying molecular picture -- how the specifically binding salt ion is reorganised around an individual protein by the field, and whether this reorganisation is spatially uniform or anisotropic -- has not yet been resolved.
Addressing this requires molecular detail (explicit, individually mobile ions) that is inaccessible to continuum double-layer descriptions, yet remains too costly for fully atomistic simulation at the concentrations and system sizes needed to connect with the phase behaviour experiments.

Here, an intermediate, coarse-grained strategy is adopted. Building on the multipole analysis of lysozyme surface charge distribution by Bo{\v{z}}i{\v{c}} and Podgornik,\cite{BozicPodgornik2017} the protein is represented as  an ellipsoid whose surface carries a minority of charged, adhesive patches -- positive and ``sticky'', mimicking preferred thiocyanate-binding regions, and negative -- embedded in an otherwise neutral, sterically repulsive shell. Na$^+$, SCN$^-$, and charge-compensating counterions are represented explicitly, interacting via combined excluded-volume and Coulomb interactions. Implicit-solvent Langevin dynamics simulations are performed using the ESPResSo package,\cite{weik2019espresso} with an applied field spanning the regime in which the orientational alignment of the protein is expected to be negligible, owing to the small permanent dipole moment of lysozyme; the ellipsoid is thus held fixed in both position and orientation on the simulation timescale, isolating the response of the ions from that of the protein itself.

With this model, the question that directly follows from the experimental observations of Ray et al.\cite{Ray2024} is addressed:  how do the salt-patch sticky interaction and an applied electric field affect the number and spatial distribution of ions adsorbed around a single protein? 
We investigate the number of adsorbed ions, the effective charge, the dipole moment, and the adsorption probability distribution. Furthermore, we validate the computational predictions through targeted new experiments.

\section{Experimental System and Simulation Model}

\subsection{Experimental methods}\label{ssec:experimental}

The experimental reference system is lysozyme dissolved in 50 mM sodium acetate buffer at pH 4.5 in the presence of NaSCN.
Lysozyme is used as a model protein to study protein phase transitions. 
Its shape resembles a prolate ellipsoid of revolution with axes $3 \times 3 \times 4.5\,\mathrm{nm}$\cite{Blake1965} and an axial ratio of about 1.5.\cite{Madani2025}
It has a total bare net charge of approximately +$11$ elementary charges at a pH of $4.5$ (in the absence of NaSCN).\cite{Tanford1972} 

NaSCN was chosen as it induces protein-protein attraction, decreasing protein solubility \cite{Guilloteau1992} at much lower salt concentrations compared to NaCl.\cite{Hentschel2021} 
This suggests that, besides the positively charged groups on the lysozyme surface, thiocyanate also binds at distinct, specific sites. The pronounced influence of SCN$^-$ arises from direct, short-range interactions with proteins,\cite{Lund2016} governed by multimodal binding that includes electrostatic pairing with charged residues, as well as dispersive and non-dispersive contacts with nonpolar groups at protein interfaces.\cite{Vaney2001,Paladino2022}
Due to the comparatively low salt concentrations, Joule heating was kept negligible under the applied field.

Sample preparation, electric field application, and optical microscopy were performed at $(20 \pm 1)\,^\circ\mathrm{C}$, following previously published procedures.\cite{Ray2024,Platten2015b} 
Lysozyme from chicken egg white (Product No. 62971) and sodium thiocyanate (Product No. S7757) were purchased from Sigma-Aldrich (Merck, Germany). 
Lysozyme powder was dissolved in acetate buffer and filtered using a low-protein-binding filter to remove undissolved material and aggregates. NaSCN stock solutions were prepared in the same buffer. The concentrations of the lysozyme and NaSCN stock solutions were determined refractometrically. Samples with typical volumes of approximately 100 $\mu$L were obtained by mixing the corresponding amounts of protein solution, salt solution, and buffer before transfer to the microscopy sample cell. 
All measurements reported here were performed at a fixed protein concentration of $20\,\mathrm{mg/mL}$, for NaSCN concentrations between 60 and 180 \,mM.
AC electric fields were applied using a function generator (Agilent 33220A). 
The custom-built sample cell consisted of indium--tin oxide (ITO)-coated glass electrodes with an electrode separation of $L = 160\,\mu\mathrm{m}$. 
Prior to use, the electrodes were thoroughly rinsed with a water--ethanol mixture to remove organic residues.
Experiments were performed at peak-to-peak voltages $U = 0$, $1.0$, $2.0$, $5.0$ and $10.0\,\mathrm{V}$ at a fixed frequency $f = 1\,\mathrm{kHz}$. 

After preparation, the samples were exposed to the applied electric field for approximately 24\,h. The microscopic morphology was monitored using a conventional optical microscope equipped with a 10$\times$ objective and a CMOS camera for digital image acquisition.
The state of the system was classified based on the observed morphology, distinguishing homogeneous solutions, solution-crystal coexistence, and phase separated states. The crystalline states predominantly consist of single crystals or crystals with a small number of arms.

\subsection{Simulations}

\begin{figure*}[t]
\centering
\begin{subfigure}[b]{0.3\linewidth}
%\centering
\includegraphics[width=\linewidth]{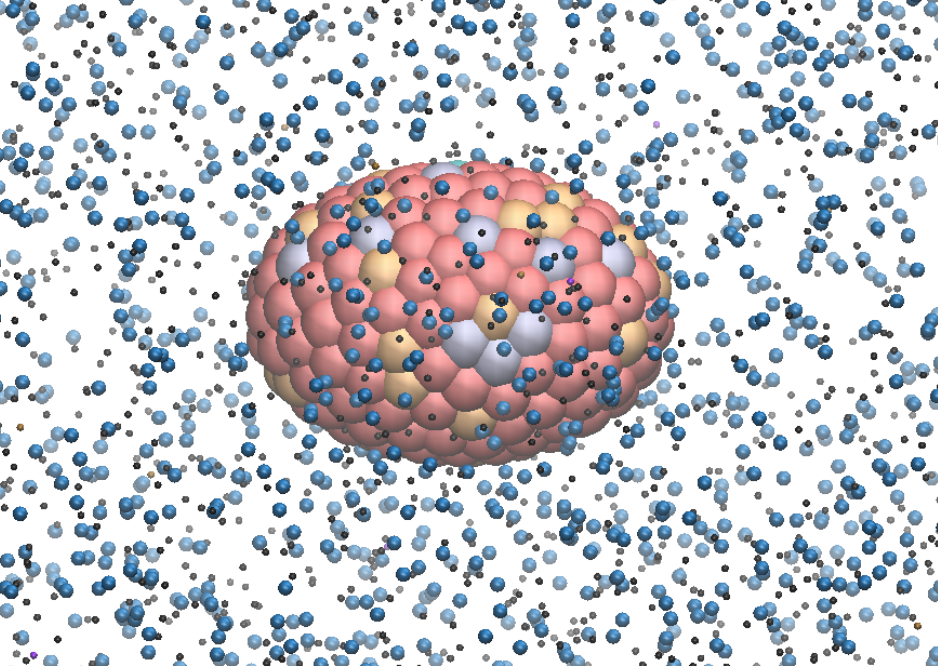}
\caption{}
\label{fig:model:a}
\end{subfigure}
\hspace{2cm}
\begin{subfigure}[b]{0.3\linewidth}
%\centering
\includegraphics[width=\linewidth]{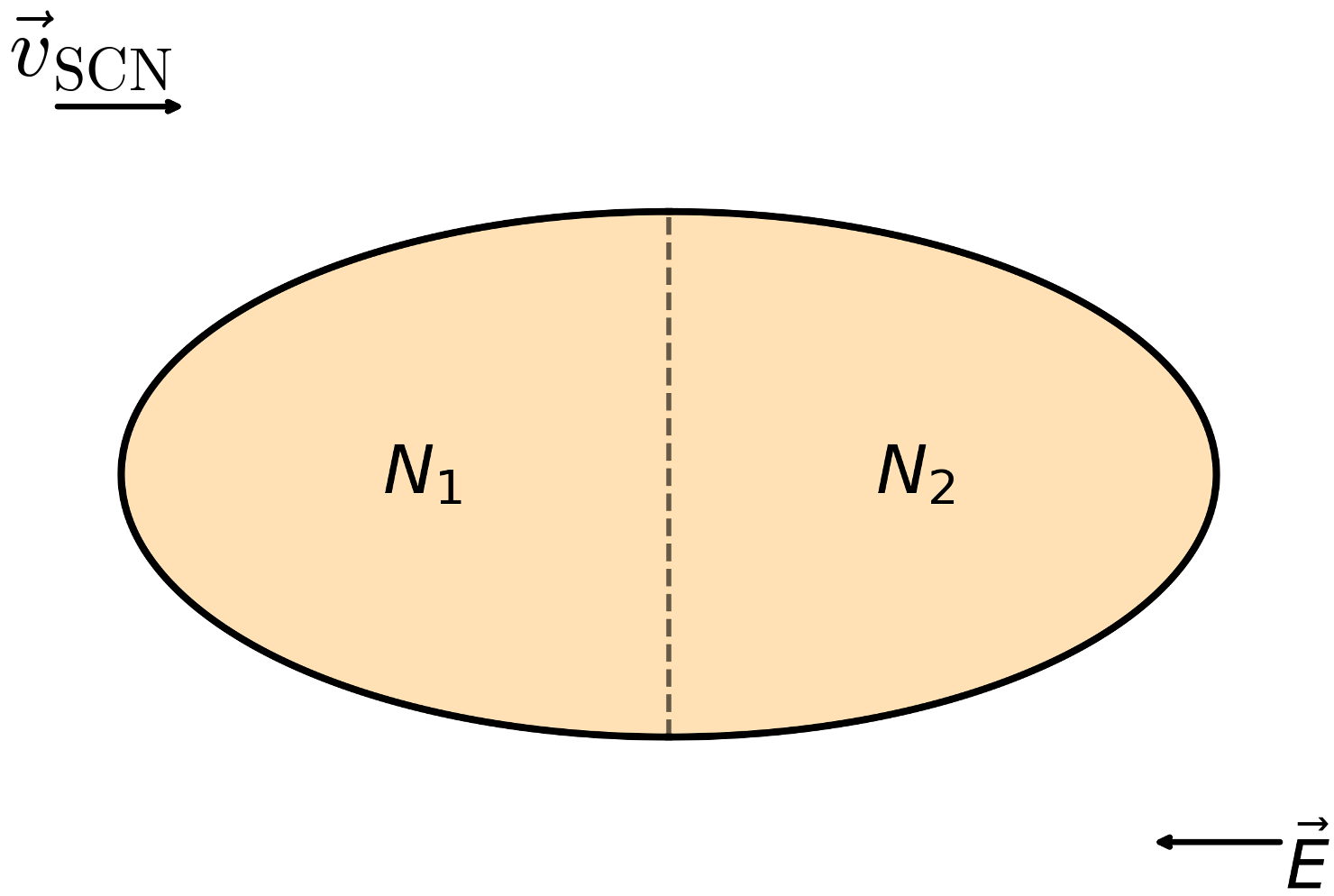}
\caption{}
\label{fig:model:b}
\end{subfigure}
\caption{Coarse-grained model of lysozyme in its ionic environment. (a) Simulation snapshot of the patchy ellipsoid -- positive patches (yellow), negative patches (pale blue), and neutral surface sites (pink), immersed in an explicit bath of Na$^+$(black), SCN$^-$(dark blue). (b) Schematic definition of the two sides, separated by a plane perpendicular to the applied field $\vec{E}$; the field is drawn antiparallel to the SCN$^-$ drift velocity $\vec{v}_{\mathrm{SCN}}$, consistent with the anion negative charge. The numbers of adsorbed ions are $N_1$ and $N_2$.}
\label{fig:model}
\end{figure*}

The ellipsoidal shape of the protein (mimicking the geometry of lysozyme) is reproduced in our simulations by a raspberry
model,\cite{weik2019espresso} shown in Fig.~\ref{fig:model}~(a): 341 spheres of
fixed diameter $\sigma_{e}$ are arranged to reproduce the experimental
axes ratio of $1.5$.  The spheres are of three kinds, distinguished by colour
in Fig.~\ref{fig:model:a}.  About $80$\% of the surface consists of neutral
patches (pink).\cite{shrake1973environment}  Of the remaining charged patches,
$14$ carry one elementary negative charge each and are non-sticky (pale blue),
while $25$ carry one elementary positive charge and are sticky (yellow), giving
a net charge of $+11\,e$ carried by lysozyme at pH~$4.5$. The model includes explicit Na$^+$ and SCN$^-$ ions, together with the counterions required for overall electroneutrality. All ions are represented as charged soft spheres with excluded volume, with diameters $\sigma_{Na}$ and $\sigma_{SCN}$, respectively (see Fig.~\ref{fig:model}~(a)).

Note that while $\text{SCN}^-$ in reality binds via multimodal interactions including non-polar regions, we deliberately restrict additional short-range potentials to charged patches here to establish a minimal model. Demonstrating that this simplified representation is already sufficient to capture the key physical mechanisms implies that incorporating additional non-polar binding sites would merely amplify the observed effects without altering the underlying physics.

The yellow patches represent the specific binding sites for thiocyanate: besides
the electrostatic interaction, they attract SCN$^{-}$ through an additional
short-range force, which represents the affinity of thiocyanate for the protein
surface relative to that of, for example, chloride.  This attraction is modelled
by a generalised Lennard-Jones potential
\begin{equation}
U_{\mathrm{LJ}}(i,j) = 4\varepsilon\!\left[\left(\frac{\sigma_e+\sigma_{SCN}}{2r_{ij}}\right)^{n} - \left(\frac{\sigma_e+\sigma_{SCN}}{2r_{ij}}\right)^{m}\right],
\label{eq:lj-patch}
\end{equation}
\noindent with $(n,m) \in \{(12,6),\,(16,8),\,(20,10)\}$, so that the range and
steepness of the attraction can be varied at fixed well depth $\varepsilon$:
$12-6$ is the standard Lennard-Jones form, whilst $16-8$ and $20-10$ are
progressively shorter-ranged.  The simulations were carried out over a wide
interval of well depths, $\varepsilon \in [0,10]\,k_{B}T$.
Hereafter, energies are given in units of $k_{B}T$, where $k_B$ is the Boltzmann constant and $T$ the temperature.

The depth $\varepsilon$ carries the chemical specificity of the
thiocyanate--patch interaction, and its magnitude can be estimated experimentally.
Titration experiments on barnase in NaSCN resolve, at salt concentrations below
about $250\,$mM, saturable binding of SCN$^{-}$ at discrete sites, most of which are in and around
the positively charged active site, -- analogous to the situation the yellow patches represent
-- with dissociation constants $K_d$ ranging from below $9$ to about
$60\,$mM.\cite{Bye2016} Similar values have been reported for lysozyme.\cite{Vlachy} For a given pair potential, $K_d$ follows from the
configuration integral over the bound state,
$K_d^{-1} = N_A \int_{\mathrm{site}} [\mathrm{e}^{-U_{\mathrm{LJ}}(r)/k_BT}-1]\,
\mathrm{d}^{3}r$ with $N_A$ the Avogadro constant,\cite{Hill1960} which gives
$K_d \simeq 13$--$40\,$mM at $\varepsilon = 3\,k_BT$ and $0.4$--$1\,$mM at
$\varepsilon = 7\,k_BT$.  The values $\varepsilon = 3$, $5$ and $7\,k_BT$ on
which we focus below thus span the measured range of site affinities.

We consider a NaSCN concentration of $100\,$mM, typical of the experiments used
to induce crystallisation.\cite{Ray2026}  With bare ion radii of
$0.102\,\mathrm{nm}$ for Na$^{+}$ and $0.213\,\mathrm{nm}$ for
SCN$^{-}$,\cite{Marcus1988} this corresponds to volume fractions of
$0.027\,\%$ and $0.24\,\%$, respectively.  Excluded volume, both between ions and
between ions and surface patches, is accounted for by a soft-core repulsion
between the corresponding beads, modelled with the Weeks--Chandler--Andersen
potential.\cite{weeks1971role}  Coulomb interactions between all charges are
treated explicitly and, owing to their long-ranged character, are evaluated with
the P$^3$M algorithm.\cite{deserno1998how}

The orientation of the lysozyme with respect to the applied field is shown in
Fig.~\ref{fig:model}~(b).  Field-induced adsorption and dissociation of
thiocyanate proceed differently on the two sides of the protein, and the
resulting imbalance gives rise to an electric dipole moment.  The permanent dipole
moment of lysozyme is approximately $25\,e\text{\AA}$,\cite{Takashima}
corresponding roughly to $\pm \frac{1}{2} e$ on either side of the protein.  This is small enough that
field-induced alignment is negligible at the field strengths considered here \cite{ray2025electric}  and, as shown below, it is much smaller
than the induced dipole moment itself (Fig.~\ref{fig:dipole-moments}).  The relatively small permanent dipole moment of the protein is therefore not accounted for in our simulations.  Moreover, given the sizes quoted above,
both translational and rotational diffusion of the ions are several orders of
magnitude faster than those of the protein.  The lysozyme is accordingly held
fixed in position and orientation, which isolates the response of the ions from that of the protein itself.

Under the applied field, each charged particle experiences an electric force; as
it accelerates, this driving force is balanced by the viscous drag of the
surrounding implicit fluid, so that a steady drift velocity is established.
Furthermore, the $1\,$kHz frequency of the AC field used in the experiment is
low in the sense that, during one cycle, the ions are displaced over distances
much larger than the size of a lysozyme.  Rather than modelling an explicit AC
field, we therefore use a DC field and represent its effect as an added velocity
component $\vec{v}_i$, constant in magnitude and directed according to the sign
of the charge (Fig.~\ref{fig:model}~(b)).

Every quantity reported below is a stationary-state average, and the simulations
are set up to sample such averages efficiently rather than reproduce the full
ion dynamics.  The friction coefficients of the Langevin thermostat are chosen
below the value corresponding to the viscosity of water, and the configurations
entering the averages are separated by intervals over which the ionic atmosphere
around the protein is completely renewed.  This approach allows to obtain accurate averaged ion configurations to calculate the spatial distribution  of adsorbed ions within feasible
simulation times. The price paid is that the simulated time and velocity scales have	no counterpart in the experiment, so the driving amplitude cannot be converted into an experimental electric field strength in SI units.
The driving field amplitude in simulations is changed by assigning different velocities $|\vec{v}|$ of ions in bulk, far away from the protein's surface.
The electric field amplitude is proportional to these velocities, which are henceforth quoted in reduced simulation units throughout the paper:  $|\vec{E}| = 0,\, 0.25,\, 0.5,\, 0.75,\,
1.0,\, 1.5,$ and $2.0$. 
Despite not being able to translate these simulation values into field strengths in SI units, the field-induced charges and dipole moments are  obtained in SI units in terms of interaction parameters in SI units.
In addition, to minimize the dependence of results on a specific patch distribution over the protein's surface, the simulations were performed for 7 different distributions and averaged over $\pm \vec{v}$ directions.
Technical details of the simulation protocol can be found in the supplementary material.

% =========================================================================
\section{Results and Discussion}

There are two competing effects that determine the number of adsorbed ions:

(i) For small field strengths, the field-induced transport of ions with  a preferential adsorption (SCN$^{-}$) towards the protein surface can lead to an increase in the number of adsorbed ions. At the same time, the concentration of ions in solution on the opposite side of the protein will diminish, leading to increased dissociation. The former increase of adsorption will most probably be more important than the latter decrease of adsorption.

(ii) For high field strengths, ions that are adsorbed will be pulled out of the attractive potential well, corresponding to the stickiness potential in Eq.~(\ref{eq:lj-patch}), by the now large electric forces. The energy needed to pull an ion out of the attractive well grows with the increasing depth of the potential, so this field-induced dissociation will be less effective for deeper attractive potentials.

It is to be noted that the probability of an ion to escape from an attractive well of the potential in Eq.~(\ref{eq:lj-patch}) is proportional to $\nu\,\exp\{U_{\mathrm{min}}\}$, where $\nu$ is an attempt-to-escape frequency and $U_{\mathrm{min}}<0$ is the depth of the attractive well in units of $k_{B}T$. For the three combinations $(n,m)$ considered here, for which $n/m=2$, the well depth is equal to $U_{\mathrm{min}} = -\varepsilon$. The escape frequency $\nu$, however, decreases with increasing width of the potential well. More successive thermal kicks that consecutively move the ion in the same direction are necessary to escape from a wider potential well. The probability that a number of statistically independent thermal kicks will move the ion in the same direction decreases with the number of such kicks. Due to the smaller escape frequency, the number of adsorbed ions will increase with increasing width of the attractive well, which can be interpreted as an effectively increased attraction. This apparent increased attraction for wider potentials will be essential to interpret the data that we find from our simulations. For simplicity, we will refer hereafter to wider potentials as being effectively more attractive or, alternatively, that the binding energy is effectively larger.

To assess the importance of these various competing phenomena, we begin the discussion by examining the total number of adsorbed SCN$^-$ and Na$^+$ ions as a function of the applied field amplitude, varying both the range and depth of the Lennard-Jones stickiness potential in Eq.~(\ref{eq:lj-patch}). We subsequently  evaluate the total effective charge of the protein to estimate the degree to which adsorption neutralises the bare positive charge of the protein. We next examine whether the spatial distribution of adsorbed ions is symmetric between the two sides of the ellipsoid -- the one facing into the ion flow ($N_1$, Fig.~\ref{fig:model}~(b)) and the one screened from it ($N_2$) -- and analyse the local charge on each half separately. We will then determine the field-induced electric dipole from the detailed charge distribution over the surface of the protein.  Since the charge distribution is a fluctuating quantity, we also report on the probability distributions of adsorbed ions on each side of the protein across the full parameter space.

\subsection{Overall Ion Adsorption}
\label{ssec:overall}

The central question we address here is whether the number of adsorbed ions attains a maximum at a certain field strength, resulting from the two competing effects discussed above, or if there is a monotonic decrease as the field strength is increased.

\begin{figure*}[t]
\centering

\includegraphics[width=0.75\linewidth]{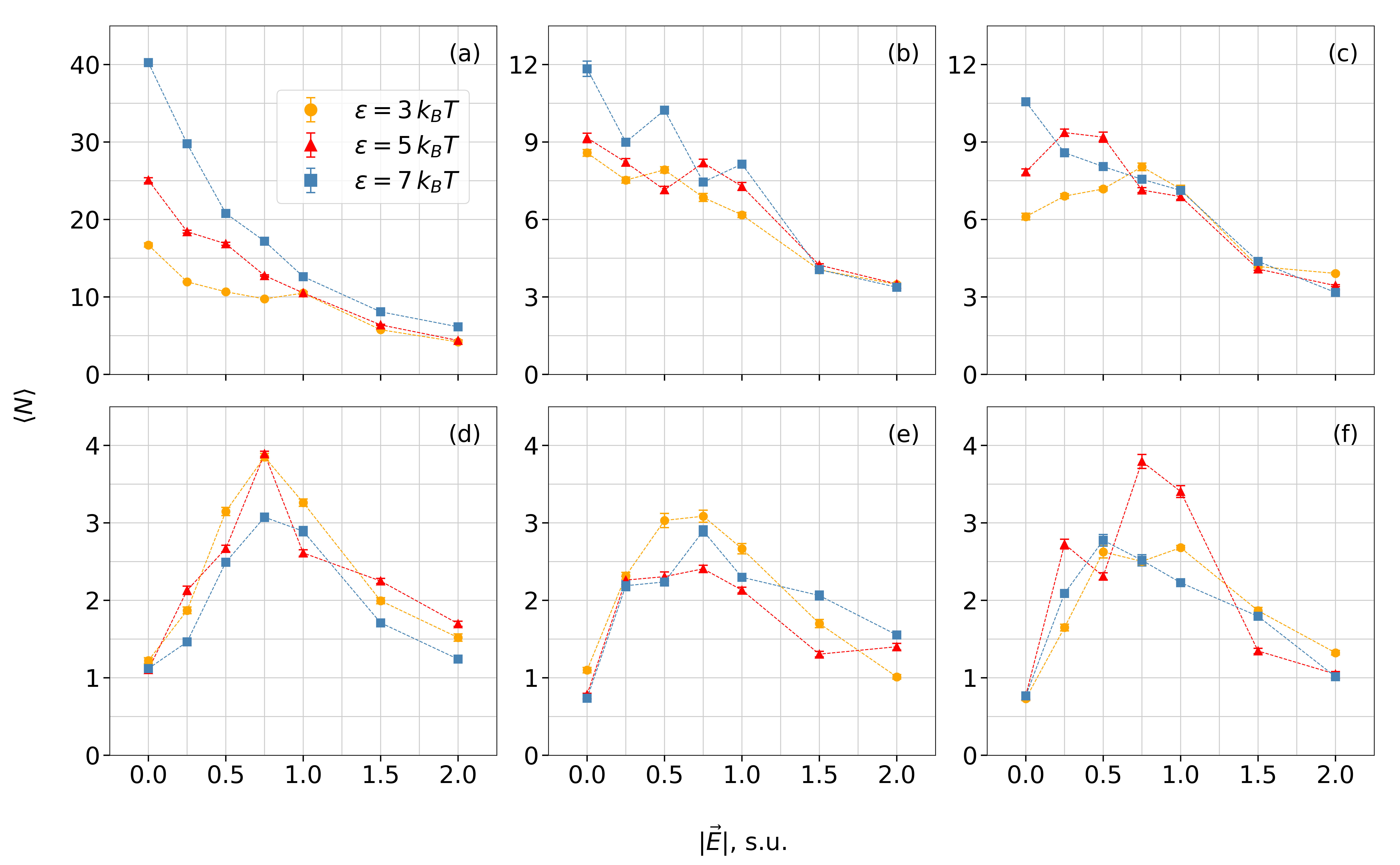}

\caption{Mean number of adsorbed ions $\langle N \rangle$ (points) with
standard error of the mean (error bars) as a function of dimensionless field
amplitude $|\vec{E}|$, for stickiness parameters $\varepsilon = 3$, $5$,
and $7\,k_BT$ (orange, red, and blue, respectively). Upper row: adsorbed
SCN$^{-}$; lower row: adsorbed Na$^{+}$. Columns correspond to the three
patch-ion interaction potentials (Eq.~\eqref{eq:lj-patch}):
(a),\,(d)~standard 12-6 Lennard-Jones; (b),\,(e)~shorter-ranged 16-8
potential; (c),\,(f)~shortest-ranged 20-10 potential. 
}
\label{fig:num_ions}
\end{figure*}

Fig.~\ref{fig:num_ions} shows the mean number $\langle N \rangle$ of adsorbed SCN$^-$ ions (upper row, panels (a)--(c)) and Na$^+$ ions (lower row, panels (d)--(f)) as a function of the dimensionless field amplitude $|\vec{E}|$, for three values of the stickiness parameter ($\varepsilon = 3,\, 5,\, 7\,k_BT$), and for each of the three potential forms mentioned above. An ion is counted as adsorbed if the distance between its centre and the nearest patch bead is less than $1.5\,\sigma_{\mathrm{cc}}$, where $\sigma_{\mathrm{cc}}$ is the centre-to-centre close-contact distance for that pair.

For the longest-ranged attractive protein-SCN$^{-}$  $12-6$ potential, the number of adsorbed SCN$^{-}$ ions decreases strictly monotonically with increasing field strength for all three values of the depth $\varepsilon$ of the potential (see Fig.~\ref{fig:num_ions}~(a)). As expected, the adsorption level at zero field increases with $\varepsilon$, and more than one ion can be captured by a sticky patch if the attraction well is broad enough, as in this case.  The monotonic behaviour persists across all stickiness values studied, indicating that the long-ranged $12-6$ potential is unable to sustain a field-enhanced adsorption regime.

The picture changes qualitatively for the $16-8$  potential (see Fig.~\ref{fig:num_ions}~(b)). First, the number of adsorbed SCN$^{-}$ ions is less than for the wider $12-6$ potential, and only one ion can be adsorbed by a patch. This is due to the fact that the effective binding energy is now smaller. In addition, the decrease in the number of adsorbed ions with increasing field strength is much less pronounced as compared to the $12-6$ potential. The degree of adsorption (within error bars) becomes essentially independent of the field strength at low field strengths. This plateau signifies a near-balance between the two competing effects discussed above.

The trend of an enhanced SCN$^{-}$-ion association as compared to dissociation for small field strengths upon narrowing the stickiness potential is confirmed for the even narrower $20-10$ potential (see Fig.~\ref{fig:num_ions}~(c)). Here, a (shallow) maximum of the number of adsorbed ions is found for $\varepsilon=3$ and $5$ at an intermediate field strength, due to the even more pronounced field-induced enhancement of ions being transported towards the protein's surface. Such an optimum is not found for the deepest potential with $\varepsilon=7$.

The above results can be interpreted as follows. Clearly, the mechanism that complies with an increase in the number of SCN$^{-}$ ions due to the transport of ions towards the protein surface at low field strengths becomes relatively more important for shorter-ranged potentials. This is attributed to the lower effective binding energy of ions for shorter-ranged potentials (as discussed above). Such a lower effective binding energy leads to more unbound patches in the absence of the field, and hence to more available patches for ions that are transported towards the protein surface to bind. This also explains why, for the narrowest potential in Fig.~\ref{fig:num_ions}~(c), the deepest potential with $\varepsilon=7$ does not exhibit a maximum. An effectively deeper potential leads to more adsorption at zero field and, therefore, to fewer unbound patches to which additional ions can bind. The range where adsorption increases with increasing field strength is larger for smaller $\varepsilon$, as can be seen from Fig.~\ref{fig:num_ions}~(b). This is similarly attributed to a larger number of free patches for less deep potentials. The reduction in the number of adsorbed ions at high field amplitude is obviously caused by the field pulling the ions out of the attractive potential well.

The lower panels (Fig.~\ref{fig:num_ions} (d)--(f)) show the corresponding adsorption of Na$^+$ ions. Since Na$^+$ does not participate in any particular sticky interaction -- its adsorption onto negatively charged regions is solely electrostatic -- its field-dependent behaviour is quite different from that of SCN$^{-}$ ions. The degree of adsorption is far lower than those observed for SCN$^-$ under every condition, indicating that specific stickiness is the primary factor governing the adsorption of SCN$^{-}$. Interestingly, Na$^+$ adsorption is modestly \textit{enhanced} by intermediate fields, reaching a shallow maximum before declining at high $|\vec{E}|$. This behaviour is interpreted as follows. Since at zero field Na$^+$ is attracted to the negatively charged, non-sticky patches by Coulomb forces, these interactions are partially screened by SCN$^-$ ions surrounding the protein. A modest field redistributes SCN$^-$ ions asymmetrically (see Sec.~\ref{ssec:asymmetry}), transiently opening up regions near the negative patches that become accessible to Na$^+$. At high field, the driving force on Na$^+$ (which is pushed in the opposite direction to SCN$^-$) dominates and sweeps it away from the protein surface. The dependence of Na$^+$ adsorption on $\varepsilon$ is negligible across all three potential forms, confirming that the stickiness parameter controls SCN$^-$ adsorption specifically, with Na$^+$ serving primarily as a spectator species at the concentrations considered.

\begin{figure}[t]
\centering

\includegraphics[width=\linewidth]{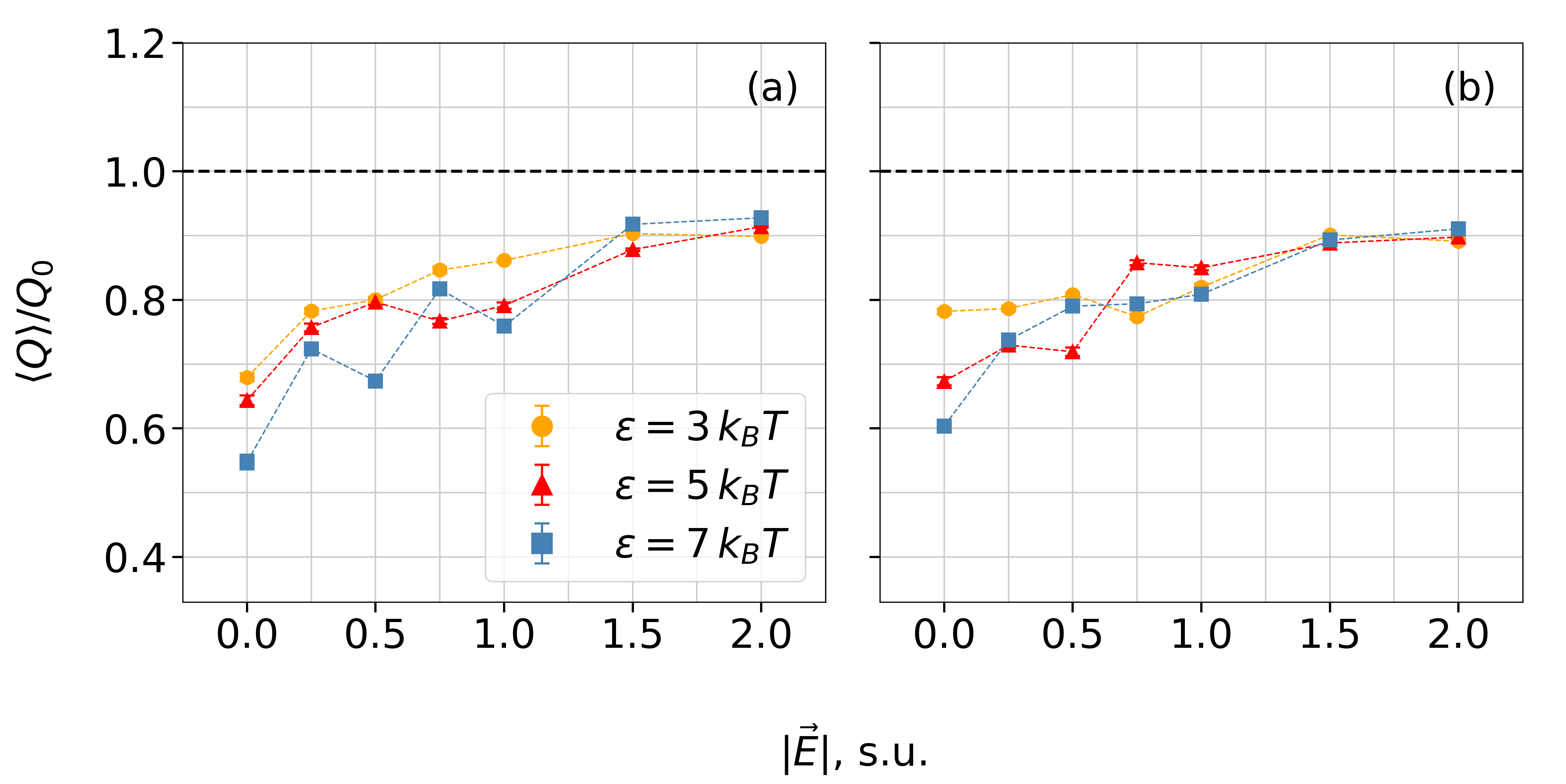}

\caption{Total effective charge $\langle Q \rangle / Q_0$ of the protein
(points) with standard error of the mean (error bars) as a function of
dimensionless field amplitude $|\vec{E}|$, normalised by the bare protein
charge $Q_0 = +11\,e$; colours as in Fig.~\ref{fig:num_ions}.
(a)~16-8 potential; (b)~20-10 potential. The horizontal dashed line marks
$\langle Q \rangle / Q_0 = 1$, \textit{i.e.}\ the bare, unscreened charge in the
complete absence of adsorbed ions. }
\label{fig:tot_Q}
\end{figure}

\subsection{Total Effective Charge}
\label{ssec:total_charge}

Having established the overall behaviour of the adsorbed ion populations, we now examine how these populations modify the effective charge of the protein as sensed by a distant counterpart -- the quantity directly relevant to the electrostatic contribution to protein-protein interactions. We henceforth restrict the charge analysis to the $16-8$ and $20-10$ forms, as these show the transition from monotonic to non-monotonic dependence of the degree of adsorption as a function of the field strength.

Fig.~\ref{fig:tot_Q} shows the total effective charge $\langle Q \rangle / Q_0$, normalised by the bare protein charge $Q_0 = +11\,e$, as a function of field amplitude for the $16-8$ (panel (a)) and $20-10$ (panel (b)) potentials. The dashed horizontal line marks the bare charge, \textit{ i.e.}, the complete absence of neutralisation by adsorbed ions.

In both cases, the total effective charge increases monotonically with $|\vec{E}|$: the protein becomes progressively less neutralised as the field increases and approaches the bare value $Q_0$ at the highest fields, where the adsorbed SCN$^-$ layer has been largely depleted. The monotonic increase of the charge for the $20-10$ system may seem to contradict the initial increase of SCN$^{-}$ adsorption for small field strengths seen in Fig.~\ref{fig:num_ions}~(c). The corresponding decrease of the total charge, however, is largely compensated by the increasing adsorption of Na$^{+}$ ions in Fig.~\ref{fig:num_ions}~(f).

The increasing positive charge with increasing field strength is in accordance with the experimentally observed shift of the LLPS line to larger SCN$^{-}$ concentrations \cite{Ray2024}. More SCN$^{-}$ ions must be added to the solution to induce phase separation in the presence of an electric field, leading to increased adsorbed SCN$^{-}$ ions, in order to  compensate for those that are stripped off by the electric field.

\begin{figure}[b]
\centering
\includegraphics[width=\linewidth]{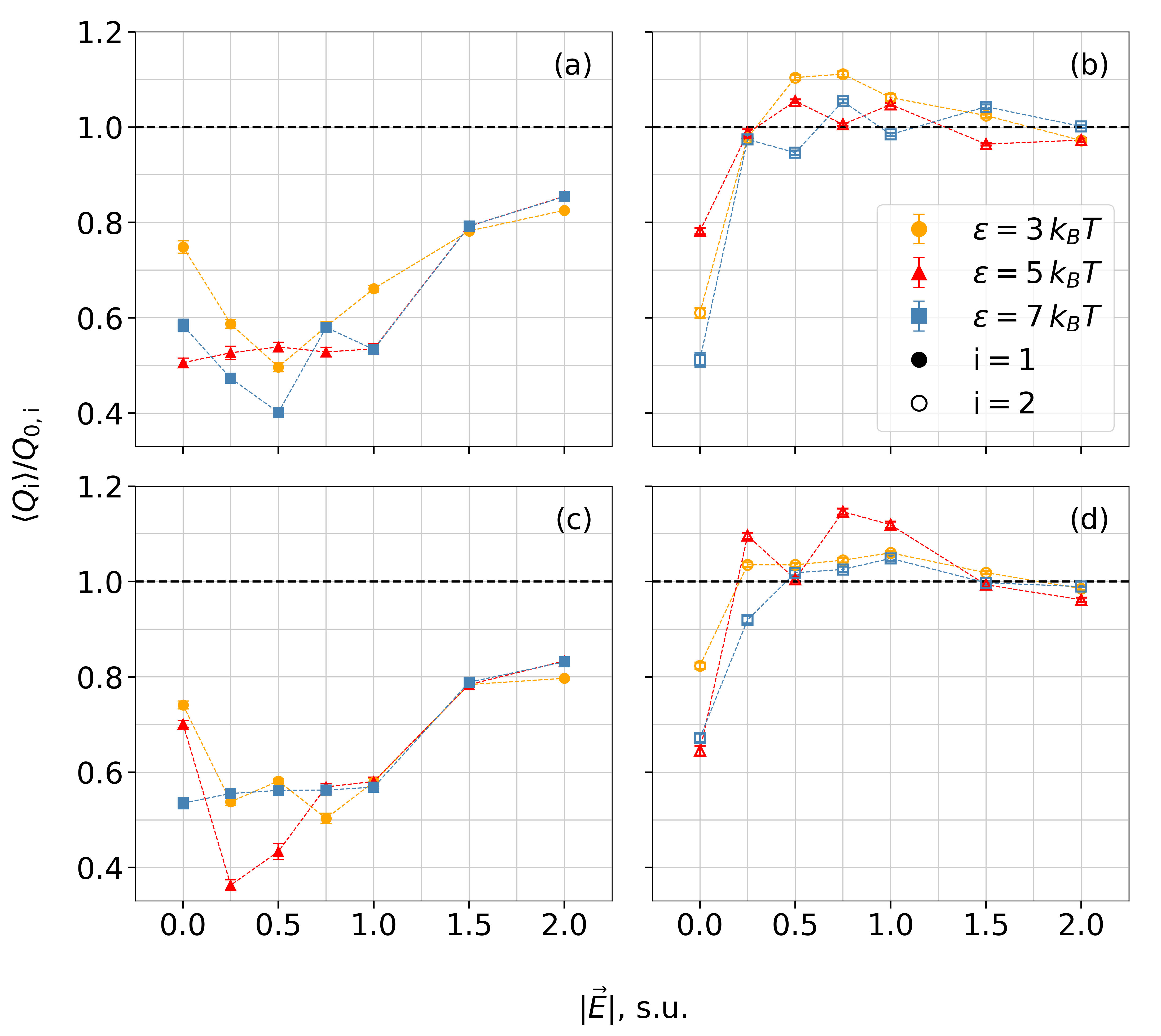}
\caption{Local effective charge on each part as a function of
dimensionless field amplitude $|\vec{E}|$, for the $16-8$ (upper row) and
$20-10$ (lower row) potentials. Points and error bars show mean and standard error of the mean; colours as in Fig.~\ref{fig:num_ions}. The horizontal dashed
line marks half the bare protein charge, $Q_0/2$, \textit{i.e.}, the expected local
charge on each side in the absence of adsorbed ions and with a
homogeneous patch distribution. (a),\,(c)~Upstream side charge $\langle Q_1 \rangle$; (b),\,(d)~downstream side charge $\langle Q_2 \rangle$.}

\label{fig:local_Q}
\end{figure}

\subsection{Field-Induced Spatial Asymmetry and Dipole Moments}
\label{ssec:asymmetry}

The global charge analysis of Sec.~\ref{ssec:total_charge} raises the question of whether the field affects both sides of the protein symmetrically or whether the breaking of translational symmetry by the directed ion drift produces a spatially heterogeneous adsorption landscape. Such an asymmetry is important, as it leads to dipolar protein-protein interactions, which might explain the experimentally observed shift of the crystallisation boundary \cite{Ray2024}.

As defined in Fig.~\ref{fig:model}~(b), the ellipsoid is divided into two parts by the plane perpendicular to the direction of ionic drift. The side facing \textit{into} the flow (the upstream side) is characterised by $N_1$ adsorbed SCN$^-$ ions and net charge $Q_1$; the downstream side, screened from the direct ion flux, by $N_2$ and $Q_2$. By symmetry, $Q_1 \simeq Q_2$ at zero field for any patch configuration.

Fig.~\ref{fig:local_Q} shows the field dependence of $\langle Q_1 \rangle$ and $\langle Q_2 \rangle$ for the $16-8$ (panels (a) and (b)) and $20-10$ (panels (c) and (d)) potentials. The asymmetry between the two sides is striking. For both potentials, the charge $\langle Q_1 \rangle$ on the upstream side shows a shallow minimum, while the charge $\langle Q_2 \rangle$ on the downstream side exhibits a maximum. The minimum on the upstream side is attributed to field-induced transport towards the upstream side. That decrease of the charge is essentially compensated by the charge increase on the downstream side. The latter is interpreted as being due to a smaller concentration of SCN$^{-}$ ions near the surface on the downstream side, leading to the dissociation of SCN$^{-}$ ions. In addition, the concentrations of associated Na$^{+}$ ions will be somewhat lower on the upstream side and larger on the downstream side, as shown in the supplementary material. Note that the monotonic increase in the total charge, as discussed in the previous subsection, is due to the compensation of the decrease and respective increase of the ionic charge on the two sides of the protein.

\begin{figure}[t]
\centering
\includegraphics[width=\linewidth]{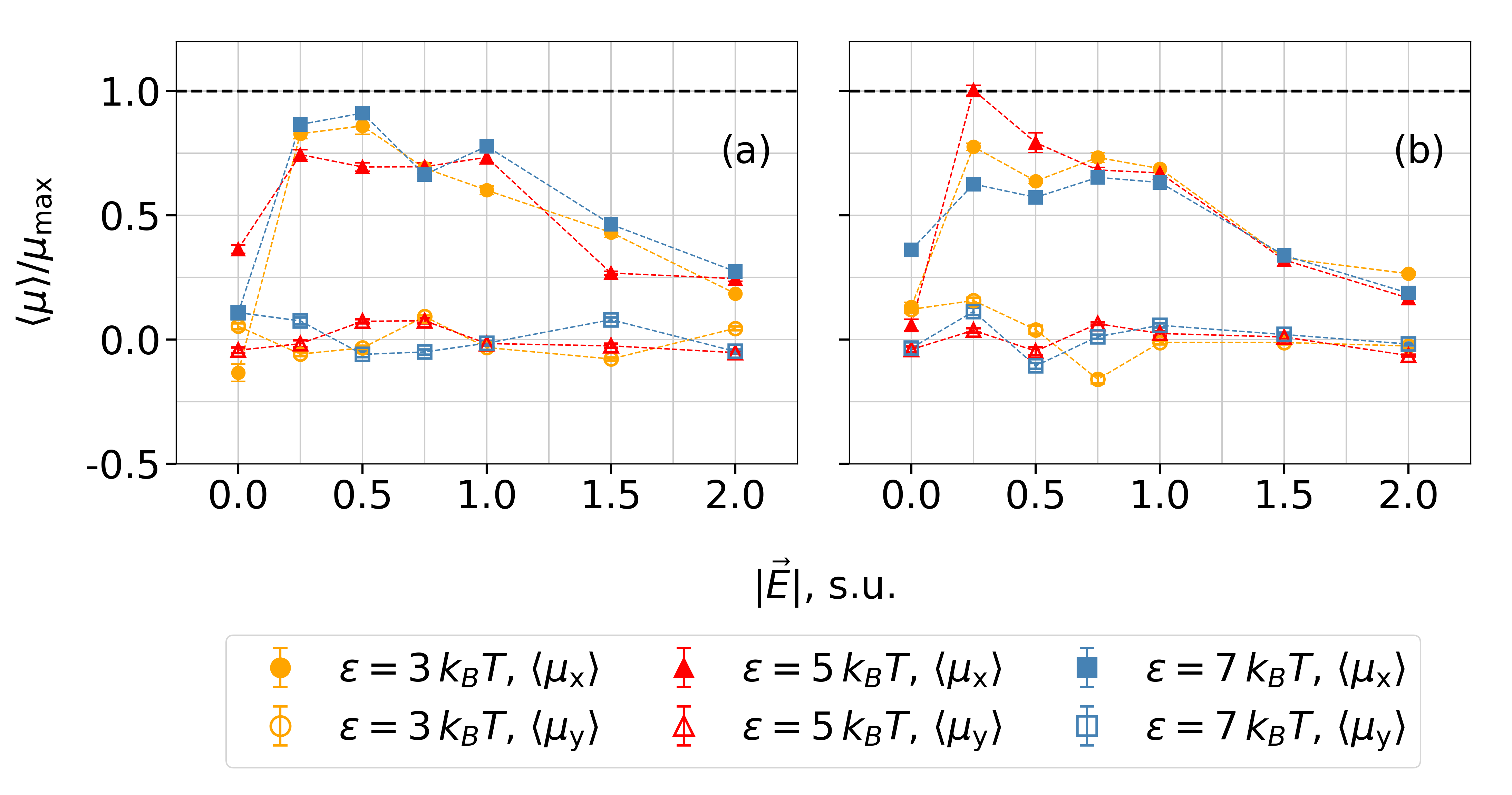}
  \caption{Dipole-moment components $\langle \mu_x \rangle$ and
    $\langle \mu_y \rangle$ of the protein (points), with standard error of
    the mean (error bars), as a function of the dimensionless field
    amplitude $|\vec{E}|$. Both components are normalised by the maximum
    dipole moment along the $x$ direction, $\mu_{x,\mathrm{max}}$.
    (a)~$16-8$ potential; (b)~$20-10$ potential, colours as in Fig.~\ref{fig:num_ions}. The dashed horizontal line marks unity, \textit{i.e.}\ the maximum of $\langle \mu_x \rangle$, corresponding to the red data point in (b).}
  \label{fig:dipole-moments}
\end{figure}
It is already obvious from Fig.~\ref{fig:local_Q} that the electric field leads to a significant dipole moment. Accurate values for the dipole moments are calculated from the detailed charge distribution and are plotted in Fig.~\ref{fig:dipole-moments}. As discussed before, different charge distributions have been simulated, the results of which are averaged. The dipole moments along the direction perpendicular to the electric field are essentially zero (showing that there is no bias concerning our choices of the charge distributions). The relevant dipole moment along the electric field shows a pronounced maximum as a function of the field strength. 

The maximum dipole moment is found to be equal to (see the supplementary material), $\mu_{x,\mathrm{max}} \approx 2.2\times10^{2}\,e\text{\AA}$, which is about ten times the permanent dipole moment of lysozyme.\cite{Takashima} Taking this into account, the calculations from our previous work \cite{ray2025electric} yield dipole-dipole interactions on the order of the thermal energy.

The substantial field-induced dipole moment aligns with the experimentally observed shift of the crystallisation boundary toward lower salt concentrations.\cite{Ray2024,ray2025electric}  
This shift has previously been attributed to field-induced anisotropic protein-protein interactions, which may have a dipolar origin. 
The present simulations support the plausibility of this mechanism. A further support of this mechanism is the experimentally observed non-monotonic shift of the crystallization boundary with increasing field strength, in accordance with the non-monotonic behaviour of the field-induced dipole moment. These experimental results are presented in Sec.~\ref{ssec:exp}.

\subsection{Adsorption Probability Distributions}
\label{ssec:probs}

\begin{figure*}[t]
\centering
\begin{subfigure}[b]{0.32\linewidth}
\centering
\includegraphics[width=\linewidth]{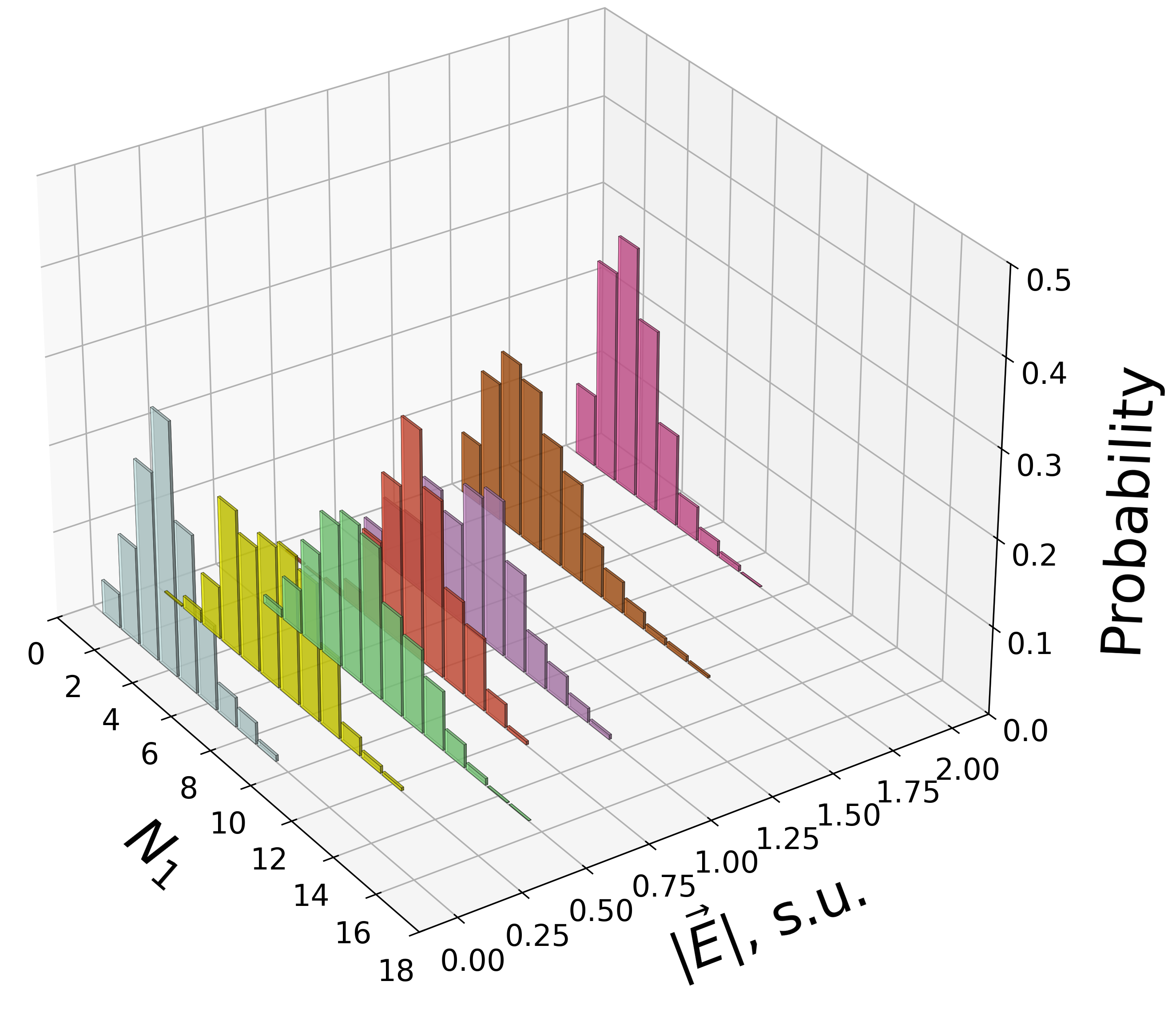}
\caption{}
\label{fig:N1_16-8_3}
\end{subfigure}
\hfill
\begin{subfigure}[b]{0.32\linewidth}
\centering
\includegraphics[width=\linewidth]{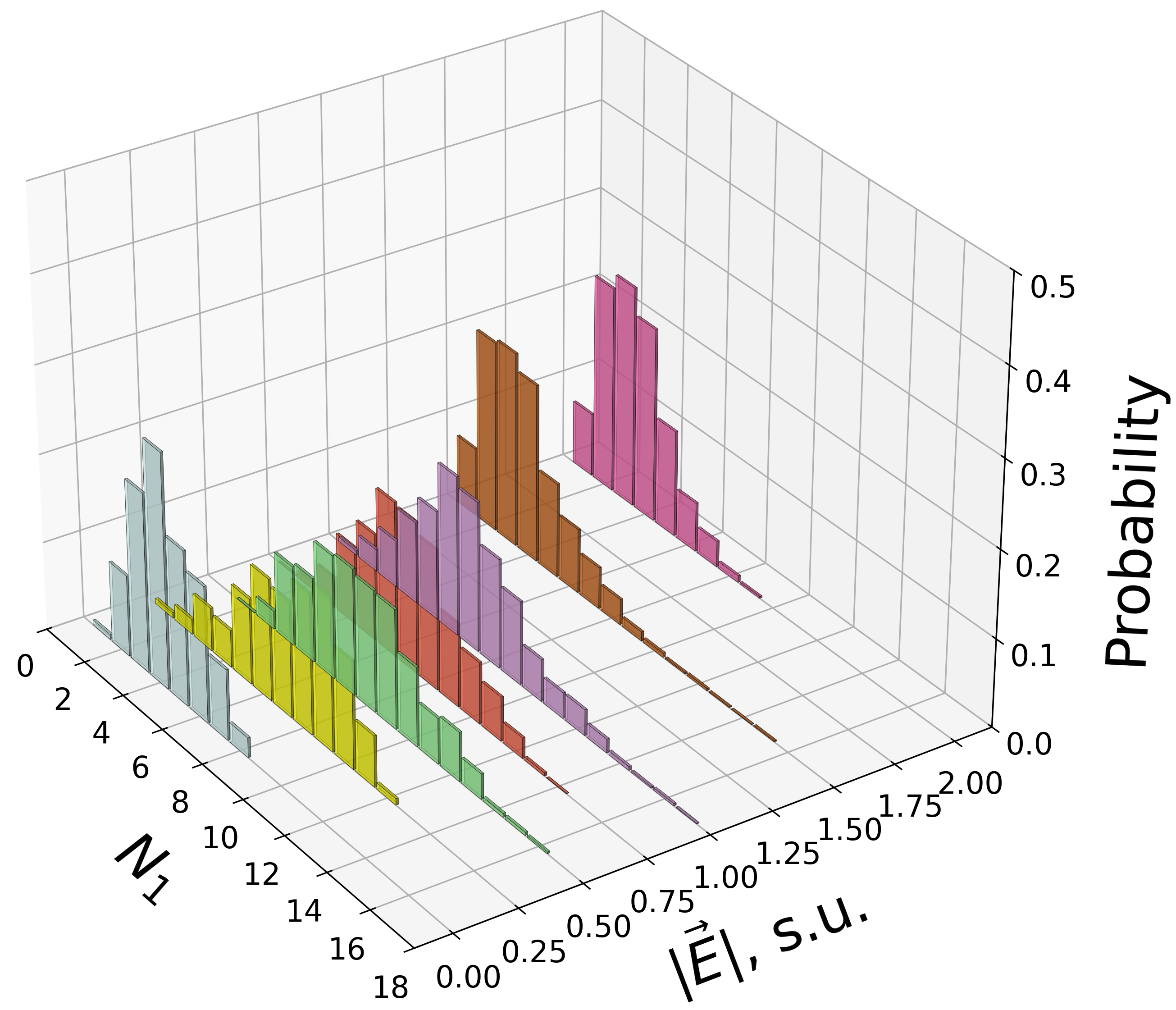}
\caption{}
\label{fig:N1_16-8_5}
\end{subfigure}
\hfill
\begin{subfigure}[b]{0.32\linewidth}
\centering
\includegraphics[width=\linewidth]{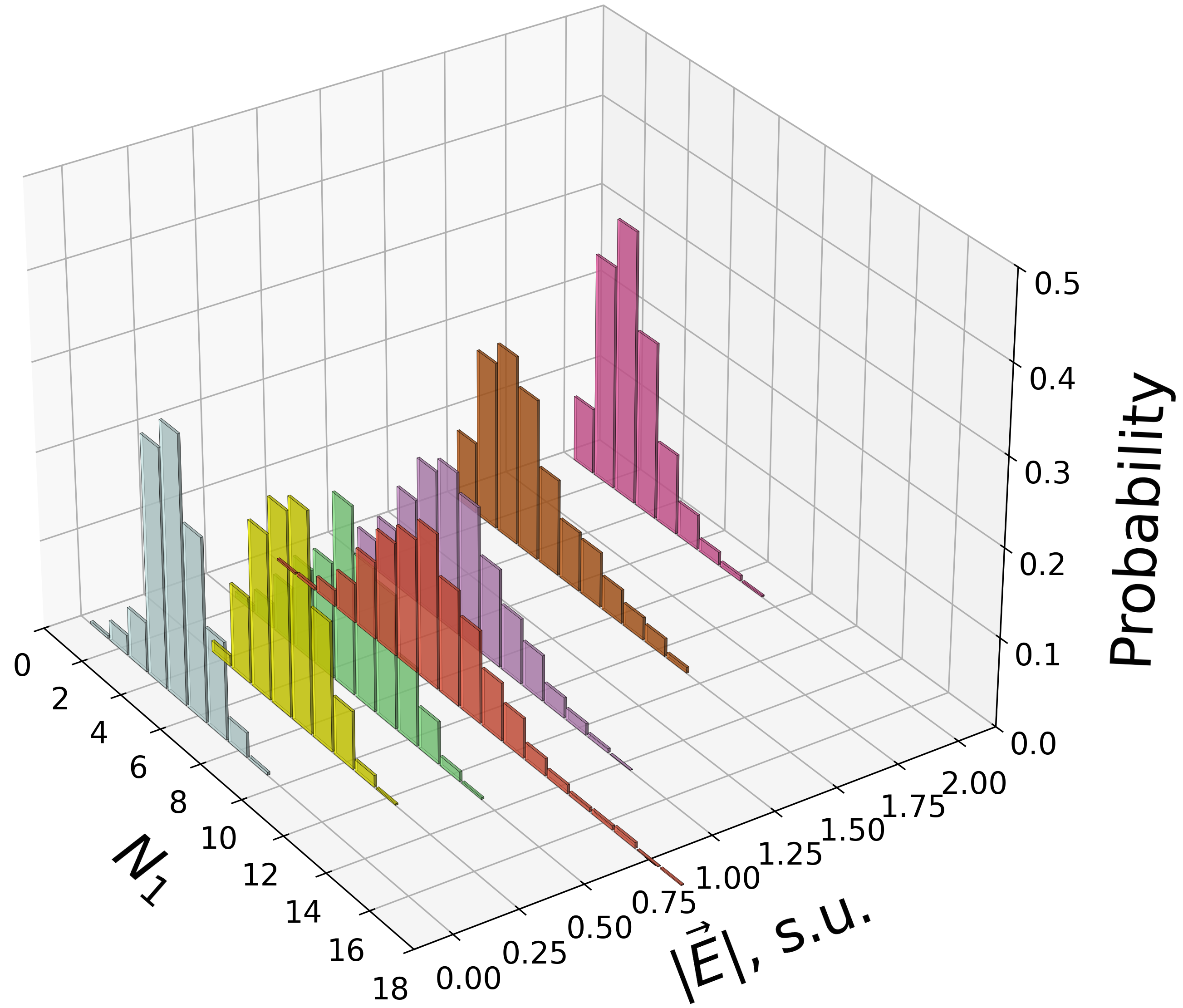}
\caption{}
\label{fig:N1_16-8_7}
\end{subfigure}
\\[6pt]
\begin{subfigure}[b]{0.327\linewidth}
\centering
\includegraphics[width=\linewidth]{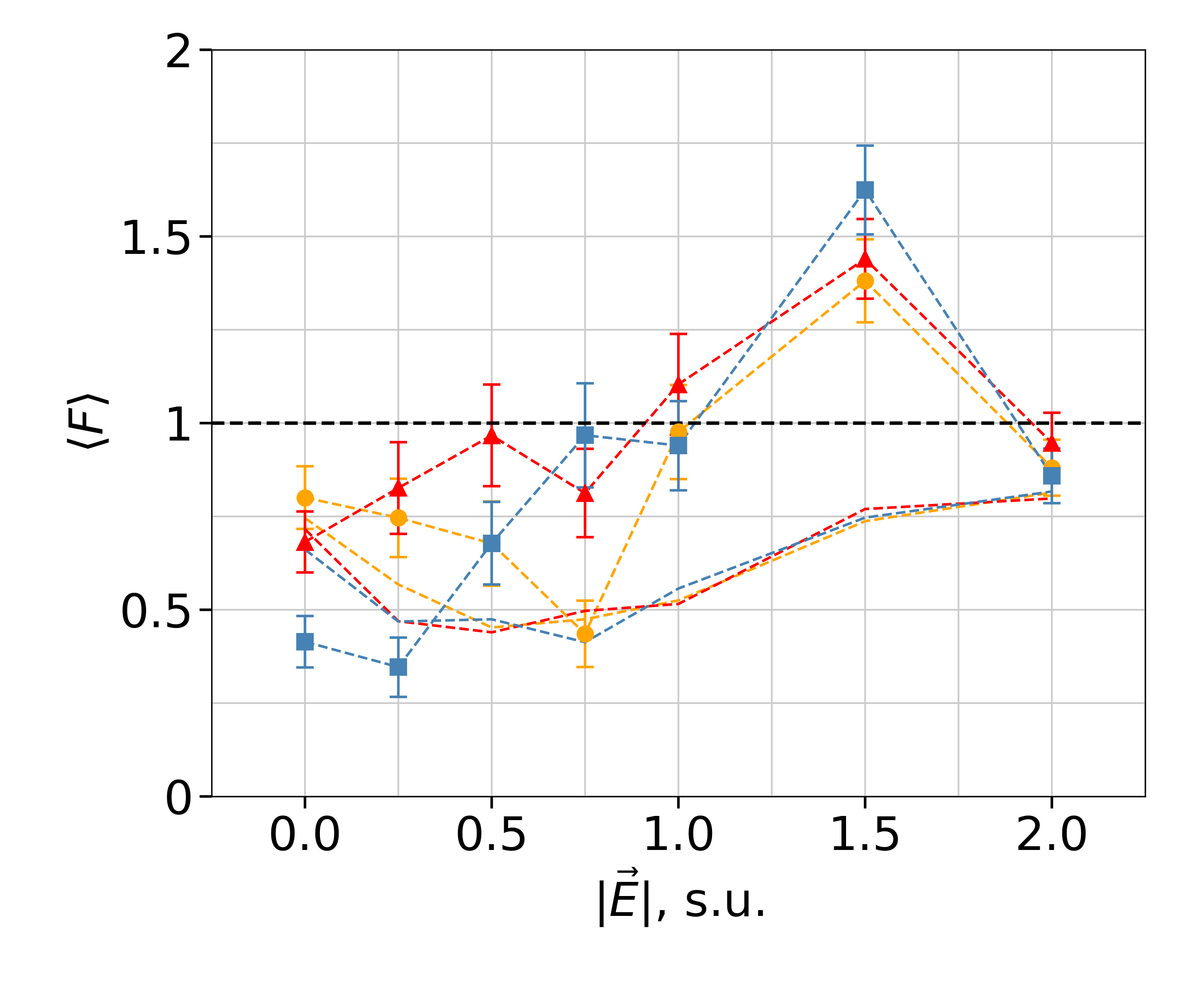}
\caption{}
\label{fig:fano_factor}
\end{subfigure}
\hfill
\begin{subfigure}[b]{0.327\linewidth}
\centering
\includegraphics[width=\linewidth]{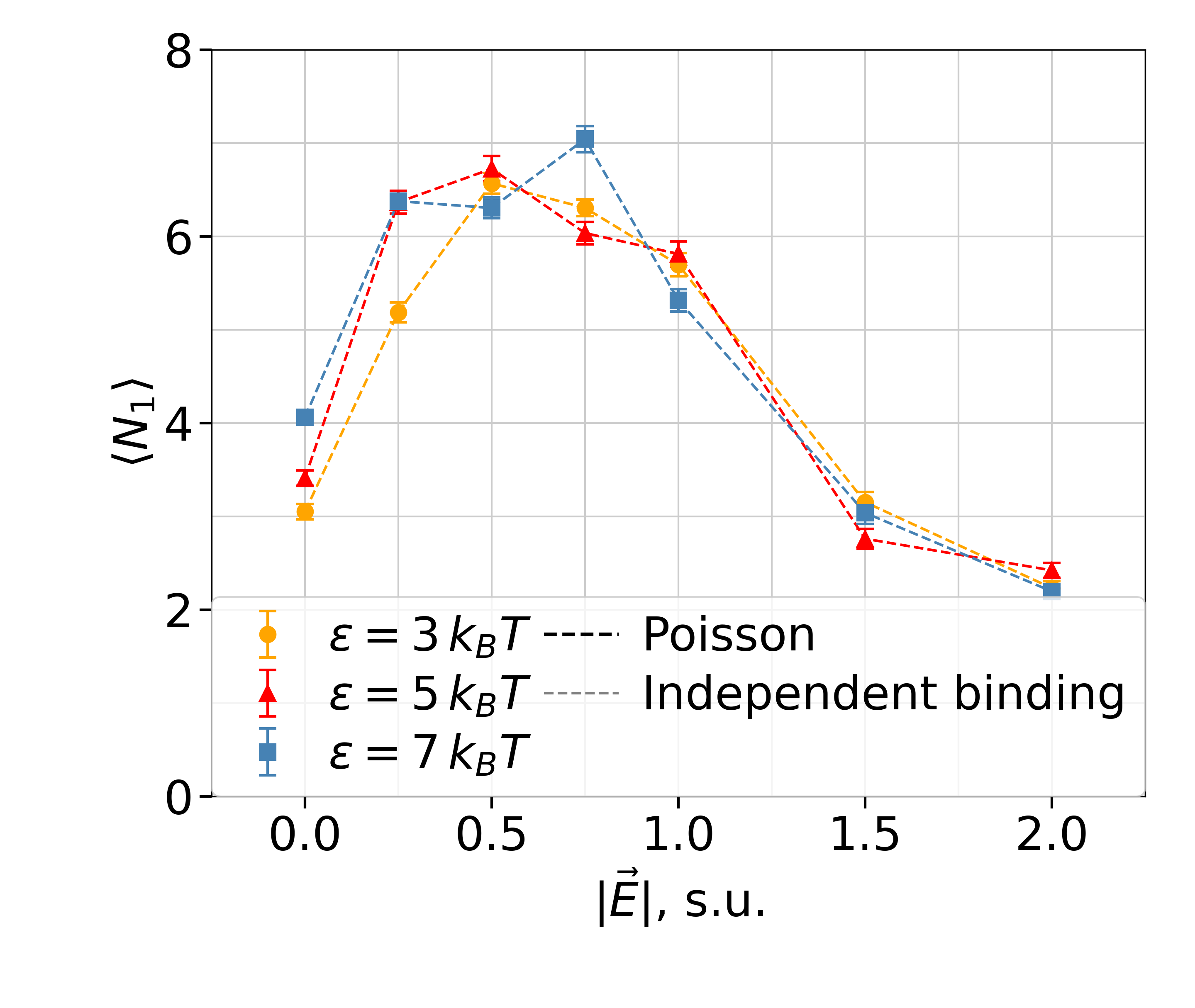}
\caption{}
\label{fig:Mean}
\end{subfigure}
\hfill
\begin{subfigure}[b]{0.327\linewidth}
\centering
\includegraphics[width=\linewidth]{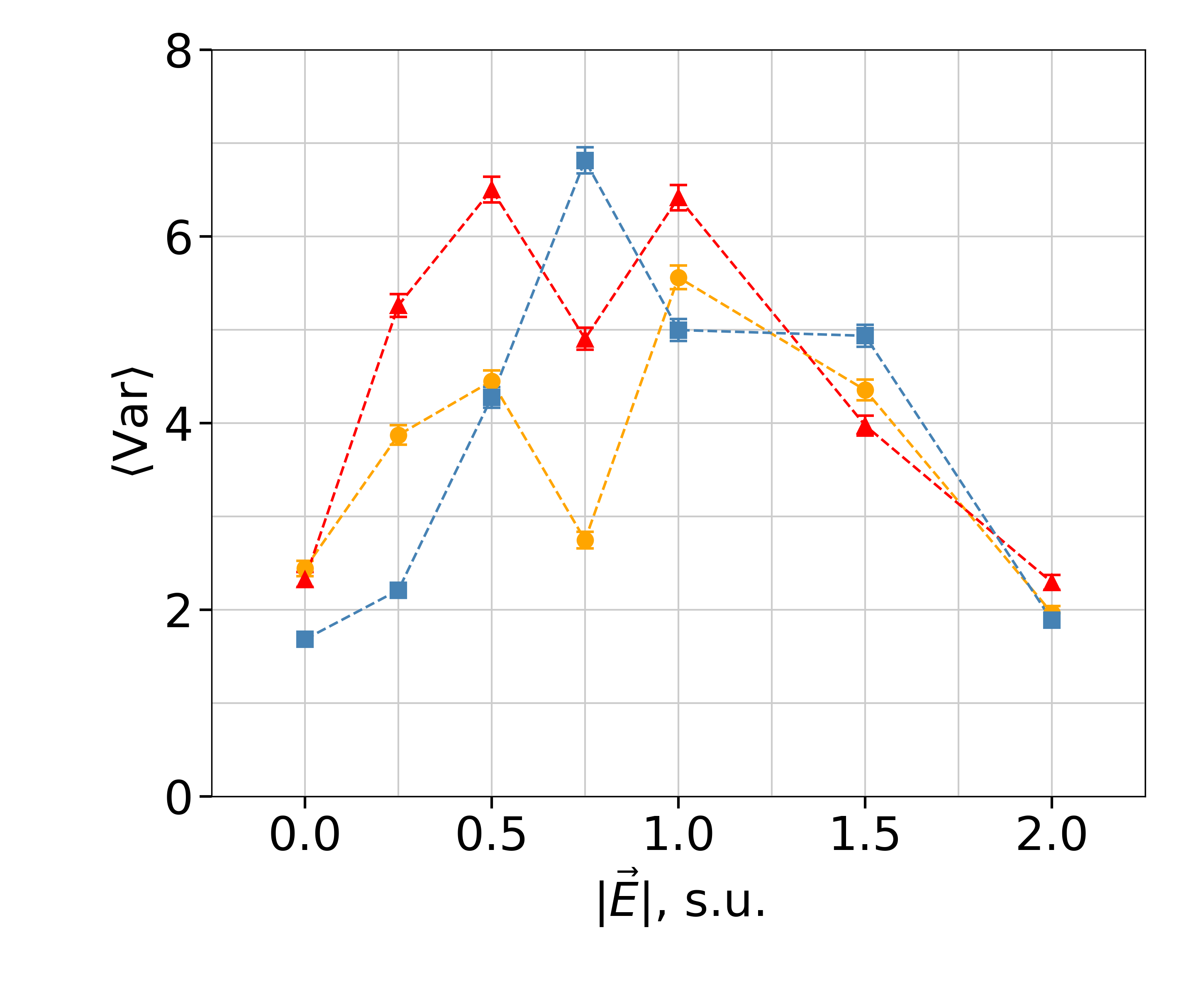}
\caption{}
\label{fig:variance}
\end{subfigure}
\caption{ Probability distributions $P(N_1)$ of the number of adsorbed
SCN$^{-}$ ions on the side of the protein exposed to the ion flux, for
the $16-8$ patch--ion potential.  (a)--(c)~$P(N_1)$ as
three-dimensional histograms over ion count $N_1$ (horizontal axis) and
dimensionless field amplitude $|\vec{E}|$ (depth axis), for
(a)~$\varepsilon = 3\,k_BT$, (b)~$\varepsilon = 5\,k_BT$ and
(c)~$\varepsilon = 7\,k_BT$; bar colour encodes the field amplitude from
zero (front, light) to maximum (rear, dark).  (d)~Fano factor
$\mathrm{var}(N_1)/\langle N_1 \rangle$: the dashed curves give the
value expected for independent occupation of the $M \simeq 12$ sticky
patches on that face, Eq.~(\ref{eq:fano-binomial}), and the
horizontal dashed line marks the Poisson value $F = 1$.  (e)~Mean
$\langle N_1 \rangle$ and (f)~variance $\mathrm{var}(N_1)$, from which
the Fano factor and the expectation in (d) are constructed.  Error bars
give the standard error of the mean over the seven patch
configurations; colours as in Fig.~\ref{fig:num_ions}.}
\label{fig:prob_N1_N2_8-16}
\end{figure*}

The mean adsorbed ion counts and charges describe only the first moment
of the adsorption statistics. To characterise the spread around these
means, we examine the probability distribution $P(N_1)$ of the number of
SCN$^{-}$ ions adsorbed on the side of the protein exposed to the ion
flux.  Fig.~\ref{fig:prob_N1_N2_8-16}~(a)--(c) show $P(N_1)$ as
three-dimensional histograms over ion count and field amplitude for the
$16-8$ potential and the three values of the stickiness parameter; the
results for the $20-10$ potential are qualitatively the same and are
given in the supplementary material.
 
With about $2100$ SCN$^{-}$ ions in the simulation box and around ten of
them adsorbed at any instant, the surrounding solution acts as an
unperturbed reservoir.  The natural  hypothesis for the adsorption
statistics is, therefore, the independent occupation of a finite set of surface
sites, as in the classical Hill–Langmuir description of adsorption and
 receptor occupancy, for which the number of occupied sites is
binomially distributed.\cite{Hill1960,BergPurcell1977}  Deviations from
this baseline, towards either larger or smaller fluctuations, are the
standard signatures of cooperative or anticooperative
binding.\cite{FrancoOnate2025}  We quantify them by the Fano factor,
\begin{equation}
  F = \frac{\mathrm{var}(N_1)}{\langle N_1 \rangle} ,
  \label{eq:fano}
\end{equation}
the ratio of the variance to the mean.  For independent occupation of an
unlimited number of sites, the counts are Poisson distributed, the
variance equals the mean, and $F = 1$; this conventional reference value
is marked by the horizontal dashed line in
Fig.~\ref{fig:prob_N1_N2_8-16} (d).

The exposed face of the protein, however, offers only a finite number
of sticky patches -- roughly half of the $25$ present on the surface, so
$M \simeq 12$. The occupancies are, therefore, 
anti-correlated by construction, and the appropriate reference is the
binomial rather than the Poisson distribution.  If each of the $M$
patches is occupied independently with probability
$p = \langle N_1 \rangle / M$, then $\mathrm{var}(N_1) = Mp(1-p)$ and
\begin{equation}
  F_{\mathrm{ind}} = 1 - \frac{\langle N_1 \rangle}{M} ,
  \label{eq:fano-binomial}
\end{equation}
\noindent which lies below unity and, because $\langle N_1 \rangle$ varies with the
applied field, is itself field dependent.
Eq.~(\ref{eq:fano-binomial}) is shown as the dashed curves in
Fig.~\ref{fig:prob_N1_N2_8-16}~(d).  Values $F > 1$, by contrast,
cannot be produced by independent occupation of any number of sites; they
require the occupancies of different patches to be positively correlated.
 
At zero field, the measured Fano factors for $\varepsilon = 3$ and $5$
coincide with this expectation; the corresponding mean and variance are
plotted in Fig.~\ref{fig:prob_N1_N2_8-16}~(e) and (f), respectively.  The adsorbed layer on the
exposed face is therefore a set of independent binding sites whose number
agrees with the patch count built into the model.  For the deepest
potential, $\varepsilon = 7$, the measured value lies below the
expectation, so that occupation is more regular than random: an adsorbed
SCN$^{-}$ suppresses binding at neighbouring patches, both sterically and
by locally compensating the positive patch charge, an effect that becomes
appreciable only once the wells are deep enough to hold ions reliably.
 
Applying the field first increases $\langle N_1 \rangle$, so the
independent-site expectation decreases: a more fully occupied face
has fewer vacant patches and correspondingly less room to fluctuate.  The
measured Fano factor instead increases, and the two move apart.
The separation grows up to $|\vec{E}| = 1.5$, where the measured values,
$1.4$--$1.6$ for all three values of $\varepsilon$, exceed the
independent-site expectation by a factor of about 2.  When patches are
filled independently of one another, the variance of the total count is
nothing but the sum of the single-patch contributions, and no such excess
is possible.  It therefore measures directly how strongly the occupancies
of different patches are correlated: under the field, the exposed face is
occupied collectively rather than site by site.  We attribute this to the
directed ion flux, which feeds every
patch of the exposed cap from the same stream, so that fluctuations in
the local supply are shared between patches instead of being independent.
Consistently, the excess is largest for the deepest potential, for which
an established occupation pattern persists longest.
 
At the highest amplitude, $|\vec{E}| = 2$, the measured values return
close to the expectation.  The adsorbed layer is by then sparse, and with
few occupied patches little correlation remains; the binomial statistics
approach the Poisson limit, as Eq.~(\ref{eq:fano-binomial}) requires
for $\langle N_1 \rangle \ll M$.  Features reproduced by all three values
of $\varepsilon$ -- the growth of the excess, its maximum at
$|\vec{E}| = 1.5$ and the return towards the independent-site value at
$|\vec{E}| = 2$ -- are significant; the point-to-point scatter at
intermediate amplitudes reflects the statistical uncertainty inherent in
a second moment.

\subsection{Experimental Field-Dependent State Diagram of Lysozyme-NaSCN Solutions}
\label{ssec:exp}

The microscopic insights derived from our simulations provide a robust mechanistic framework for the field-induced phase boundary shifts reported previously \cite{Ray2024,ray2025electric} for a fixed field condition. Specifically, the simulations suggest that the electric field exerts a dual effect: it increases the effective net charge of the protein, which suppresses LLPS, while simultaneously inducing a dipole moment that promotes the directed interactions favouring crystallisation.

A central result arising from this model is that the induced dipole moment reaches a maximum at a certain field strength.
Assuming this field-induced effect is the dominant driver governing crystallisation, one would naturally anticipate a corresponding non-monotonic dependence of the crystallisation boundary.
To test this hypothesis, we performed targeted experiments mapping the protein-salt phase diagram as a function of the applied AC field at a fixed protein concentration of $20\,\mathrm{mg/mL}$. 
By systematically determining the crystallisation and LLPS boundaries for various field strengths, we obtained the transition salt concentrations separating homogeneous solution from crystal--solution coexistence and the crystalline regime from the phase separated region. 

\begin{figure}[!htbp]
\centering
\includegraphics[width=0.75\linewidth]{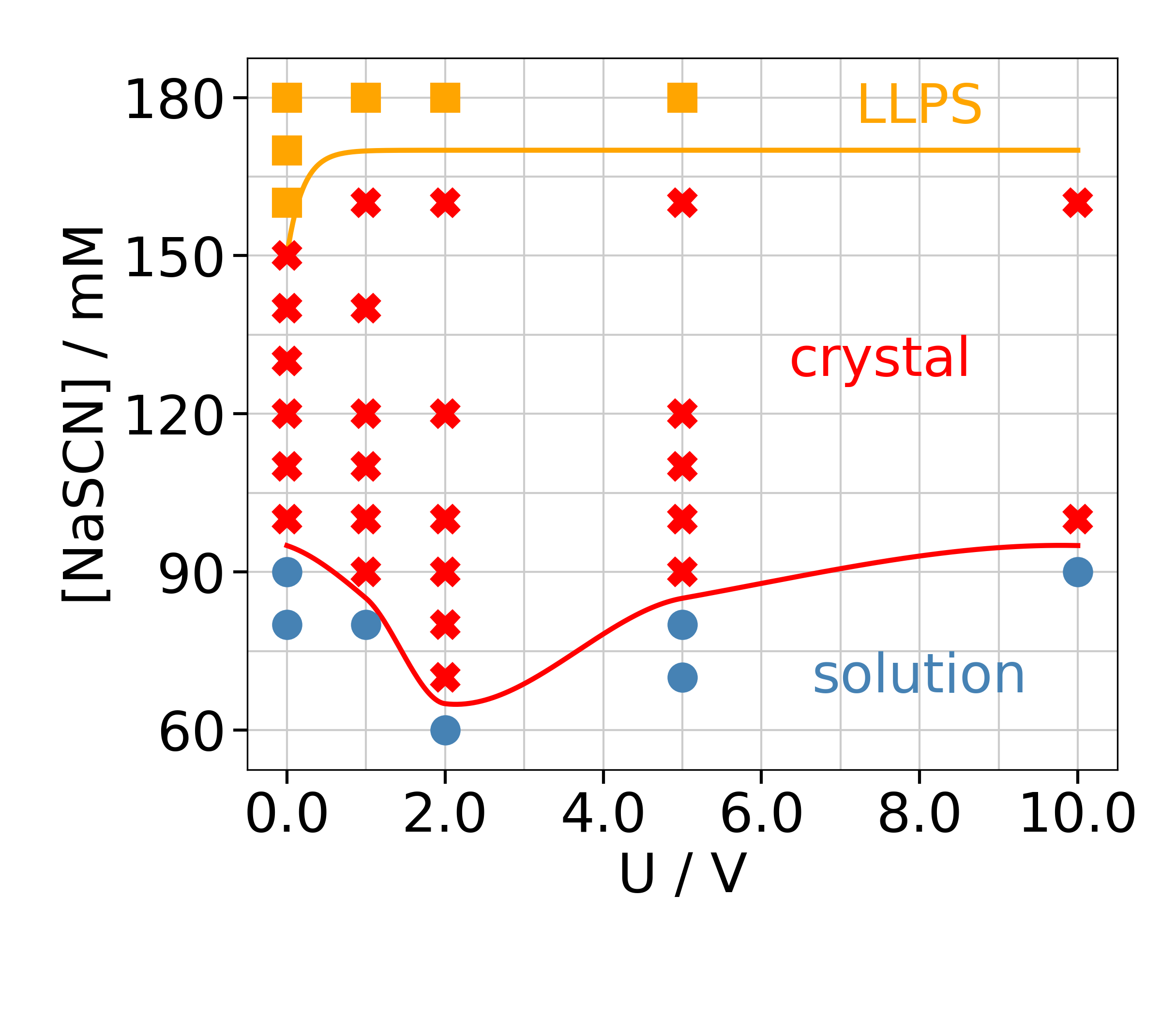}
  \caption{Field-dependent experimental state diagram in the salt concentration vs. field amplitude plane (expressed as applied peak-to-peak voltage $U$) at a fixed protein concentration of 20 mg/mL with homogeneous solution (blue circles), solution--crystal coexistence (red crosses), and phase separated states (orange squares). Lines indicating the crystallisation boundary (lower red line) and LLPS boundary (upper orange line) are guides to the eye.}
  \label{fig:exp}
\end{figure}

The experimental results, summarised in Fig.~\ref{fig:exp}, reveal a pronounced non-monotonic dependence of the crystallisation boundary on the field strength:
Upon application of the AC field, the boundary initially shifts toward lower salt concentrations, indicating field-enhanced crystal nucleation.
At $U = 1\,\mathrm{V}$, the boundary shifts by $10\,\mathrm{mM}$ relative to the field-free state.
This effect is maximised at $U = 2\,\mathrm{V}$, corresponding to a reduction of approximately $30\,\mathrm{mM}$ in the crystallisation salt concentration.
At higher voltages ($U = 5\,\mathrm{V}$), the shift diminishes, with the boundary returning to its field-free position at $U = 10\,\mathrm{V}$.
While LLPS occurs at $160\,\mathrm{mM}$ in the absence of an external field, applying a field shifts this threshold to $180\,\mathrm{mM}$, already for very small applied voltages. 

The non-monotonic behaviour of the crystallisation boundary, characterised by a distinct minimum in the crystallisation salt concentration, serves as experimental evidence for the scenario suggested by the simulations. 
The observed non-monotonicity of field-promoted crystallisation provides evidence that the underlying mechanism is driven by the field-induced dipole moment, confirming the consistency between the simulations and the experimental phase behaviour.
Furthermore, LLPS is governed by the magnitude of the overall attractions, with charge being the dominant electrostatic contribution. Consequently, the experimentally observed, field-induced suppression of LLPS aligns with the increase in net charge seen in the simulations, which enhances repulsive interactions.

% =========================================================================
\section{Summary and Conclusion}

A coarse-grained, patchy-ellipsoid simulation model of lysozyme has been developed in which explicit sodium and thiocyanate ions interact with a heterogeneously charged protein surface via tunable short-range sticky potentials and long-range Coulomb forces. Implicit-solvent Langevin dynamics simulations of a single protein in its ionic environment are performed across a systematic grid of patch-ion potential forms and stickiness parameters. The simulations address the number of ions bound to the protein, the protein's total charge and dipole moments, as well as the fluctuations of the number of adsorbed ions as a function of the applied field strength. The simulations are motivated by the experimentally observed electric field-induced shift of the liquid-liquid phase separation (LLPS) line and the crystallisation boundary for the lysozyme-NaSCN system.\cite{Ray2024,ray2025electric}
They identify the microscopic mechanisms behind these shifts, which had previously only been conjectured, and they are accompanied here by new, targeted experiments that map the phase diagram as a function of the field amplitude and test the prediction that follows from them.

The total number of specifically adsorbed SCN$^-$ ions depends weakly non-monotonically on the field strength only for short-ranged interaction potentials. Weak-to-moderate fields enhance adsorption due to field-induced ion transport of SCN$^{-}$ ions towards the protein's surface. Upon increasing the field strength, ions are pulled out of the attractive potential well, leading to a decrease in the number of adsorbed ions. For longer ranged potentials, a monotonic decrease is observed. The interpretation of this observation is that the effective attraction is stronger for longer-ranged potentials due to a relatively smaller attempt frequency for an ion to escape from the potential well. This leads to more bound ions, leaving fewer unbound patches available for ions that are transported to the protein's surface. Ions being pulled out of the potential well dominate the field dependence of the number of adsorbed ions, simply because there are more bound ions than unbound patches. 

Contrary to the weakly non-monotonic dependence of the number of adsorbed SCN$^{-}$ ions (for narrow potentials), the total charge of the protein increases monotonically with increasing field strength. The decrease of the total charge that the shallow maximum in SCN$^{-}$ adsorption would otherwise produce for the short-ranged potential is compensated by the simultaneous uptake of weakly adsorbing Na$^{+}$ ions. The resulting monotonic increase of the total charge leads to the experimentally observed upshift of the LLPS line: \cite{Ray2024,ray2025electric} the field-induced dissociation of SCN$^{-}$ ions must be compensated by adding more ions to the solution to arrive at the same attractive protein-protein forces to induce phase separation.

The adsorption characteristics on the upstream side (the side of the protein towards which SCN$^{-}$ ions are transported) and the downstream side of the protein are quite different. For sufficiently short-ranged potentials, the charge at the upstream side first decreases with increasing field strength and subsequently increases. As before, this can be attributed to the adsorption of ions at small fields due to ion transport, and the subsequent pulling-off of ions at higher fields. On the downstream side, there is a pronounced increase in the charge due to the diminished concentration of SCN$^{-}$ in solution near the protein's surface, leading to dissociation. The resulting field-induced dipole moment depends non-monotonically on the field strength and reaches, at its maximum, some ten times the permanent dipole moment of lysozyme, large enough for dipolar protein-protein interactions of the order of the thermal energy. The experimental crystallisation boundary measured here indeed passes through a minimum as the field amplitude is increased (Fig.~\ref{fig:exp}), and is thus attributed to the similar behaviour of the anisotropic, dipolar protein-protein attractions.
		
The adsorbed layer is, moreover, not a set of independently occupied sites, where the probability for an adsorption would be independent of the occupancy of a neighbouring patch. On the exposed face, the Fano factor of the number of adsorbed ions rises well above the value expected for independent occupation of the available patches and above unity, which independent occupation of any number of sites cannot produce. The cap is therefore filled collectively rather than patch by patch, which we attribute to the directed ion flux feeding every patch from the same stream. Since the induced dipole moment $\mu$ is proportional to the difference in the numbers of ions adsorbed on the two sides, this correlated occupancy makes $\langle \mu^2 \rangle$ appreciably larger than $\langle \mu \rangle^2$: protein-protein interactions acquire a contribution from correlated dipole fluctuations in addition to that from the mean dipole, which the single-protein picture used here cannot yet quantify.

Placing this connection on a quantitative footing requires two further steps. The simulations should first be extended to two proteins to obtain the (anisotropic) pair-interaction potential. That potential can subsequently be used in a coarse-grained many-protein simulation to establish the phase behaviour directly.

\section*{Supplementary Material}

See the supplementary material for the simulation units, model geometry and charge scaling; the interaction potentials; the equations of motion and their integration; the simulation protocol and averaging; and additional results.

\begin{acknowledgments}
A.J.\ and S.S.K.\ acknowledge the Austrian Science Fund (FWF) doc.funds grant ELLIPSE (grant DOI 10.55776/DOC112) and FWF project DEMMoN (grant DOI 10.55776/PAT4120124). D.R., L.K., M.M., J.K.G.D., and F.P.\ acknowledge financial support by the German Research Foundation (DFG Grant No.\ 495795796).
\end{acknowledgments}

\section*{Author Declarations}

\subsection*{Conflict of Interest}

The authors have no conflicts to disclose.

\subsection*{Author Contributions}
%%% >>> PLEASE CHECK: JCP asks for CRediT roles. The mapping below is inferred
%%% from the original contributions statement -- verify and complete it. <<<

\textbf{Agaya Johnson}: Investigation (lead); Formal analysis (lead); Software (lead); Writing -- original draft (equal).
\textbf{Debes Ray}: Investigation (equal).
\textbf{Lisa Keminer}: Investigation (equal).
\textbf{Mahnoush Madani}: Investigation (equal).
\textbf{Jan K. G. Dhont}: Conceptualization (equal); Supervision (equal); Writing -- original draft (equal).
\textbf{Florian Platten}: Conceptualization (equal); Supervision (equal); Writing -- original draft (equal).
\textbf{Sofia S. Kantorovich}: Conceptualization (equal); Supervision (equal); Writing -- original draft (equal).
All authors discussed the results and commented on the manuscript (Writing -- review \& editing).

\section*{Data Availability}

The data that support the findings of this study, together with the data analysis scripts, are openly available at \url{https://www.dropbox.com/scl/fo/ahcqxxemwfqtef5eu9lxa/AIgV1YUVfgzSWTfmJWVW28k?rlkey=db1ougl85jbxaioduk0n85rmc&dl=0}. Additional data are available from the corresponding authors upon reasonable request.

% References: REVTeX with the aip/jcp options uses the AIP numeric style (aipnum4-2) automatically.
\bibliography{references}

\end{document}